\documentclass{article}
\usepackage[preprint]{neurips_2026}
\usepackage[T1]{fontenc}
\usepackage[utf8]{inputenc}
\usepackage{microtype}
\usepackage{graphicx}
\graphicspath{{figs/}}
\usepackage{booktabs}
\usepackage{xcolor}
\usepackage{hyperref}
\usepackage{caption}
\usepackage{listings}
\definecolor{reclink}{RGB}{0,72,133}
\definecolor{hit}{RGB}{204,227,253}
\definecolor{soft}{RGB}{102,102,102}
\hypersetup{colorlinks=true, linkcolor=reclink, citecolor=reclink, urlcolor=reclink}
\newcommand{\arxivref}[1]{\href{https://arxiv.org/abs/#1}{arXiv:#1}}
\newcommand{\doiref}[1]{\href{https://doi.org/#1}{doi:\nolinkurl{#1}}}
\newcommand{\hfref}[1]{\href{https://huggingface.co/#1}{\nolinkurl{huggingface.co/#1}}}
\newcommand{\hit}[1]{\colorbox{hit}{\strut #1}}
\newcommand{\ds}{\textsc{rustspots}}
\newcommand{\nAllRepos}{1,468}

\newcommand{\nAllSaved}{8,113}
\newcommand{\nBmAll}{20.1}
\newcommand{\nBmFile}{13.4}
\newcommand{\nBmFunc}{41.4}
\newcommand{\nBmLine}{15.4}
\newcommand{\nCandFileMax}{300}
\newcommand{\nCandFileMedian}{127}
\newcommand{\nCandFileMin}{3}
\newcommand{\nCandFuncMax}{238}
\newcommand{\nCandFuncMedian}{34}
\newcommand{\nCandFuncMin}{2}
\newcommand{\nCandLineMax}{434}
\newcommand{\nCandLineMedian}{61}
\newcommand{\nCandLineMin}{4}
\newcommand{\nCharsAfter}{449}
\newcommand{\nCharsBefore}{1,287}

\newcommand{\nDecoyMistral}{78.3}
\newcommand{\nDecoyQwen}{80.7}
\newcommand{\nDecoyTasks}{83}
\newcommand{\nFirstRight}{5,189}
\newcommand{\nFixRepos}{1,939}
\newcommand{\nFixes}{47,856}
\newcommand{\nGapEven}{21.1}
\newcommand{\nGapEvenCi}{[18.6, 23.5]}
\newcommand{\nGapRaw}{35.7}
\newcommand{\nGapRawCi}{[31.9, 39.5]}
\newcommand{\nGlimmerAll}{60.2}
\newcommand{\nGlimmerAllCi}{[56.4, 64.0]}

\newcommand{\nGlimmerFile}{50.9}
\newcommand{\nGlimmerFileCi}{[46.1, 55.7]}

\newcommand{\nGlimmerFunc}{82.3}
\newcommand{\nGlimmerFuncCi}{[75.5, 88.4]}

\newcommand{\nGlimmerLine}{58.0}
\newcommand{\nGlimmerLineCi}{[53.0, 63.1]}

\newcommand{\nGlimmerRecent}{-0.7}
\newcommand{\nGlimmerRecentCi}{[-7.9, 6.2]}
\newcommand{\nGlimmerVsMistral}{0.3}
\newcommand{\nGlimmerVsMistralCi}{[-2.3, 3.0]}
\newcommand{\nGlimmerVsQwen}{3.9}
\newcommand{\nGlimmerVsQwenCi}{[1.3, 6.6]}
\newcommand{\nHistory}{3,019}
\newcommand{\nHistoryNew}{36.6}
\newcommand{\nHistoryOld}{72.3}
\newcommand{\nHistoryShare}{59.5}
\newcommand{\nLongListGlimmer}{47.7}
\newcommand{\nLongListMistral}{39.5}

\newcommand{\nLongListTasks}{86}

\newcommand{\nMistralAll}{59.9}
\newcommand{\nMistralAllCi}{[56.6, 63.2]}

\newcommand{\nMistralFile}{47.1}
\newcommand{\nMistralFileCi}{[41.6, 52.9]}

\newcommand{\nMistralFunc}{79.6}
\newcommand{\nMistralFuncCi}{[72.8, 85.7]}

\newcommand{\nMistralLine}{62.5}
\newcommand{\nMistralLineCi}{[58.1, 67.1]}

\newcommand{\nMistralRecent}{-2.2}
\newcommand{\nMistralRecentCi}{[-9.6, 4.8]}
\newcommand{\nMistralVsQwen}{3.6}
\newcommand{\nMistralVsQwenCi}{[0.7, 6.5]}

\newcommand{\nNamesAnswerShare}{17.4}
\newcommand{\nNewBefore}{36.0}
\newcommand{\nNoDecoyGlimmer}{83.7}

\newcommand{\nNoDecoyQwen}{77.6}
\newcommand{\nNoDecoyTasks}{98}
\newcommand{\nOnlyGrading}{83}
\newcommand{\nPullRequests}{330,219}
\newcommand{\nQuestions}{100,359}

\newcommand{\nQwenAll}{56.3}
\newcommand{\nQwenAllCi}{[52.7, 59.8]}

\newcommand{\nQwenFile}{45.1}
\newcommand{\nQwenFileCi}{[39.8, 50.8]}

\newcommand{\nQwenFunc}{79.0}
\newcommand{\nQwenFuncCi}{[72.6, 85.0]}

\newcommand{\nQwenLine}{55.6}
\newcommand{\nQwenLineCi}{[51.0, 60.1]}

\newcommand{\nQwenRecent}{0.0}
\newcommand{\nQwenRecentCi}{[-6.9, 6.8]}
\newcommand{\nRandomAll}{6.7}
\newcommand{\nRandomFile}{2.6}
\newcommand{\nRandomFunc}{11.2}
\newcommand{\nRandomLine}{8.5}
\newcommand{\nRepeated}{39}
\newcommand{\nReposBenchmark}{33}
\newcommand{\nReposEligible}{3,285}
\newcommand{\nReposFound}{4,397}
\newcommand{\nReposLicense}{1,079}
\newcommand{\nRightAnswers}{5,077}
\newcommand{\nSaysRecallShare}{43.1}
\newcommand{\nSecondTries}{7,605}
\newcommand{\nSolvedAll}{402}

\newcommand{\nSolvedAllShare}{46.6}
\newcommand{\nSolvedNone}{251}

\newcommand{\nSolvedNoneShare}{29.1}

\newcommand{\nTeacherAttempts}{17,501}
\newcommand{\nTeacherSolved}{6,006}
\newcommand{\nTeacherTasks}{9,886}
\newcommand{\nTestFile}{350}
\newcommand{\nTestFixes}{862}
\newcommand{\nTestFunc}{181}

\newcommand{\nTestLine}{331}
\newcommand{\nTestNewShare}{37.5}

\newcommand{\nTestRepos}{144}
\newcommand{\nTestRows}{862}

\newcommand{\nThirdTries}{10}
\newcommand{\nTold}{5,032}
\newcommand{\nToldHistoryShare}{59.7}
\newcommand{\nTrainCites}{230}
\newcommand{\nTrainFile}{859}
\newcommand{\nTrainFixes}{2,310}
\newcommand{\nTrainFunc}{723}
\newcommand{\nTrainLargestRepo}{54}
\newcommand{\nTrainLine}{922}
\newcommand{\nTrainNewShare}{51.4}

\newcommand{\nTrainOneRowRepos}{627}

\newcommand{\nTrainRepos}{1,324}
\newcommand{\nTrainRows}{2,513}

\newcommand{\nTrainTestFormat}{9}
\newcommand{\nUnmatched}{2,552}
\newcommand{\nUnsaved}{112}
\newcommand{\nUnsavedFlagged}{111}
\newcommand{\nUnseenLines}{72}
\newcommand{\nValCompile}{50}
\newcommand{\nValOk}{693}
\newcommand{\nValTried}{3,016}
\newcommand{\nYearRows}{2016--2022 & 167 & 59.3 {\scriptsize [52.0, 66.5]} & 66.5 {\scriptsize [60.7, 72.3]} & 62.9 {\scriptsize [56.5, 69.0]} \\
2023 & 101 & 54.5 {\scriptsize [43.8, 64.8]} & 53.5 {\scriptsize [42.5, 63.8]} & 59.4 {\scriptsize [48.7, 69.4]} \\
2024 & 107 & 51.4 {\scriptsize [40.8, 61.1]} & 61.7 {\scriptsize [50.6, 71.3]} & 60.7 {\scriptsize [50.5, 70.3]} \\
2025 & 164 & 59.1 {\scriptsize [52.0, 66.1]} & 59.1 {\scriptsize [51.8, 66.7]} & 61.0 {\scriptsize [52.8, 68.3]} \\
2026 & 323 & 55.4 {\scriptsize [49.2, 61.4]} & 58.2 {\scriptsize [52.5, 64.1]} & 58.5 {\scriptsize [52.1, 65.1]} \\}

\title{rustspots: Finding the Code to Change\\ in Real Rust Bugs}

\author{%
  Anik Jha\\
  Independent Researcher\\
  \texttt{anik.k.jha@gmail.com}%
}

\begin{document}
\maketitle

\begin{abstract}
We present \ds{}, a dataset for training and testing one step of bug fixing in Rust: finding the code to change. It covers
\nAllRepos{} repositories, more than five times as many as the Rust part of SweLocMulti. Given a bug report and file paths or
code from before the fix, a model names the files, functions or lines that the fix changed. A script scores all \nTestRows{}
benchmark questions in under a second, with no builds and no model as judge. The \nTrainRows{} training questions come with
answers and reasoning from an open model, and share no repository, owner or fix with the benchmark. Three open-weight models
solve \nQwenAll\% to \nGlimmerAll\% of the benchmark, against \nBmAll\% for word matching, and \nSolvedNoneShare\% of the
questions beat all three. Of the right first answers we saved, \nHistoryShare\% used phrases such as ``I recall'' or ``the
actual fix'', and we removed them.
\end{abstract}

\begin{center}\small Dataset and scoring script: \hfref{datasets/anik-jha/rustspots}\end{center}

\section{Introduction}

A coding agent that is asked to fix a bug first has to decide where to look. Benchmarks that run the project's tests after an edit, such as SWE-bench \citep{r2310_06770}, measure
the whole job at once, so a failure does not say whether the model looked in the wrong place or wrote the wrong change.

Our earlier study of code repair \citep{r2609_00854} took the suspect lines from failing tests. Writing a whole new solution
worked in 40 cases where rewriting only those lines failed, and the reverse happened in 3. Here a model has to find the place
to change from a bug report and the project's paths or code.

\begin{figure}[!b]
\centering
\begin{minipage}[t]{0.98\linewidth}\small
\textbf{Bug report} (\texttt{google/comprehensive-rust}, issue 2335): \textit{``\texttt{cargo check} fails in cxx demo if
\texttt{CARGO\_TARGET\_DIR} is set''}, followed by the compiler output.
\end{minipage}\\[5pt]
\begin{minipage}[t]{0.30\linewidth}\scriptsize
\textbf{\small 1. Which files?}\\[1pt]
{\color{soft}Shown: the report and 66 paths}\\[3pt]
\ttfamily
mdbook-course/src/course.rs\\
mdbook-course/src/lib.rs\\
{\color{soft}...}\\
\hit{.../blobstore/build.rs}\\
.../blobstore/src/main.rs\\
{\color{soft}...}
\end{minipage}\hfill
\begin{minipage}[t]{0.265\linewidth}\scriptsize
\textbf{\small 2. Which functions?}\\[1pt]
{\color{soft}Shown: the report and 2 whole files}\\[3pt]
\ttfamily
.../blobstore/build.rs\\
\hspace*{1em}\hit{main}\\
.../blobstore/src/main.rs\\
\hspace*{1em}main\\
\hspace*{1em}{\color{soft}...}
\end{minipage}\hfill
\begin{minipage}[t]{0.41\linewidth}\scriptsize
\textbf{\small 3. Which lines?}\\[1pt]
{\color{soft}Shown: the report and that function}\\[3pt]
\ttfamily
\hit{1 | fn main() \{}\\
2 | \ cxx\_build::bridge("src/main.rs")\\
3 | \ \ .file("src/blobstore.cc")\\
4 | \ \ .flag\_if\_supported("-std=c++14")\\
5 | \ \ .include(".")\\
\hit{6 | \ \ .include("../../../target/cxx...")}\\
7 | \ \ .compile("cxxbridge-demo");
\end{minipage}
\caption{\textbf{One bug, asked at three levels.} Shaded places are the right answers. The real fix
replaced the hard-coded path on line 6 and inserted new code below line 1. New code has no line number in the old file,
so the line just above it (line 1) counts as the answer. Paths are shortened. All three questions are in the training set.}
\label{fig:example}
\end{figure}

This paper is about deciding where to look, in Rust. Rust projects have their own benchmark for whole fixes
\citep{r2602_22764}, and a large multilingual training set for ranking functions includes Rust \citep{r2512_20482}.
We add questions at three levels of detail that a script can score in seconds, and training examples that show reasoning
as well as an answer.

Our contributions are:
\begin{itemize}\itemsep1pt
\item \textbf{A benchmark} of \nTestRows{} questions about files, functions and lines (Figure~\ref{fig:example}), from
\nTestRepos{} repositories whose owners do not appear in the training set. Every answer is scored by a short script,
with no model as judge and no builds to run.
\item \textbf{A training set} of \nTrainRows{} questions from \nTrainRepos{} repositories, with model-written reasoning
that ends in a right answer.
\item \textbf{Baselines and a difficulty analysis}: three open-weight models, word matching and simple guesses, broken
down by task, by how many places there are to choose from, and by the year of the fix.
\item \textbf{A look at the reasoning behind right answers.} We count how often it uses phrases about remembering the
project or its fix, relate this to the date of the fix and the length of the reasoning, and report how the data changed when we removed those examples.
\end{itemize}

\section{Related datasets}
\label{sec:related}

\begin{table}[t]
\centering\small
\caption{\textbf{Rust data for finding or fixing bugs.} Counts are for the Rust part only, as reported by each paper; a dash
means none, or not stated. ``Asks for'' is what an answer must name. SweLocMulti is the training set
of SweRank+. \ds{} covers more than five times as many repositories as the Rust part of SweLocMulti. It also has file and line questions, and training examples with reasoning.}
\label{tab:related}
\setlength{\tabcolsep}{4pt}
\begin{tabular}{@{}lllll@{}}
\toprule
Dataset & Rust part & Repos & Asks for & Made to train \\
\midrule
Rust-SWE-bench \citep{r2602_22764} & 500 tasks & 34 & a working fix & -- \\
Multi-SWE-bench \citep{r2504_02605} & 239 tasks & 10 & a working fix & -- \\
SWE-Explore \citep{r2606_07297} & 31 issues & -- & lines solvers read & -- \\
MM-IssueLoc \citep{r2607_15205} & 27 tasks & -- & file, function & -- \\
RustMizan \citep{r2607_04729} & 42 flaws & 25 & function, line & -- \\
Open-SWE-Traces \citep{r2606_16038} & 21,735 agent runs & -- & a working fix & coding agents \\
SweLocMulti \citep{r2512_20482} & 22,255 examples & 269 & function & rankers \\
\midrule
\ds{} (ours) & \nTestRows{} + \nTrainRows{} & \nAllRepos{} & file, function, line & reasoning models \\
\bottomrule
\end{tabular}
\end{table}

Table~\ref{tab:related} compares the closest datasets with Rust in them.

\paragraph{Training data.} SweRank \citep{r2505_07849} trains models that rank code for an issue, using a dataset built
from public GitHub repositories. SweRank+ \citep{r2512_20482} extends the idea to ten languages with a dataset called SweLocMulti. Its Rust part has 5,879
pull requests from 269 repositories, all with more than 1,000 stars, and yields 22,255 examples. Each example pairs an issue with
a changed function and similar unchanged ones. That suits training a ranker. \ds{} covers more than five
times as many repositories as that Rust part. It asks for files and lines as well as functions, and its training examples include reasoning, for models that answer in text. LocAgent \citep{r2503_09089} and CodeScout \citep{r2603_17829} train models to find code by exploring a
repository. Our questions fit in one prompt instead. Open-SWE-Traces \citep{r2606_16038} records coding agents as they work on
real pull requests. It has 21,735 runs on Rust, and 51.7\% of its runs across all languages include reasoning. Those runs end in
a patch. Our training examples name where the fix changed the code, and every final answer passed the scorer.

\paragraph{Benchmarks.} Rust-SWE-bench \citep{r2602_22764} and Multi-SWE-bench \citep{r2504_02605} test whole fixes. We kept
their Rust repositories out of \ds{}, so that training on our data does not
mean training on those projects. SWE-Explore
\citep{r2606_07297} scores which lines an agent finds. Its labels are the regions that successful agents read, while
ours are the places the fix changed. RustMizan \citep{r2607_04729} asks for the function and lines of memory-safety
vulnerabilities, in code that compiles. MdEval \citep{r2411_02310} includes bug localization in 20 languages.
MM-IssueLoc \citep{r2607_15205} asks which files and functions to change for reports that come with images. It has 652 tasks, 27 of
them on Rust.

\paragraph{What models remember.} Datasets built from public code share a risk: a model may already know the fix. \citet{r2506_12286} found that models
could often name the file to change in SWE-bench Verified from the issue text alone, and did so less often for repositories outside
SWE-bench. \citet{r2609_06780} audited agents during testing and counted attempts to use an existing solution, including
one recalled from memory. They leave out mere talk about what the project's real code or fix might look like. In
Section~\ref{sec:history} we count that talk, in answers meant for training. In a medical setting, \citet{r2610_03176}
showed a teacher model the answer, found that the student copied phrases that gave this away, and improved the student by
filtering them out. We never showed our model the answer.

\section{How the dataset was built}
\label{sec:build}

\begin{figure}[t]
\centering
\includegraphics[width=0.92\linewidth]{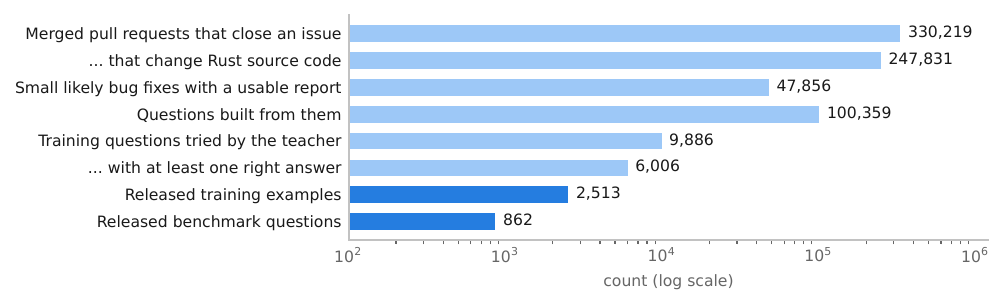}
\caption{\textbf{From \nPullRequests{} pull requests to the release.} One fix can give up to three questions from
its report. The teacher is the model that wrote the training reasoning. We stopped it once the training set had passed 2,500 examples. The
benchmark does not go through the teacher.}
\label{fig:funnel}
\end{figure}

\paragraph{Repositories.} We searched GitHub for Rust repositories with at least 500 stars that are not forks or
archived, and found \nReposFound{}. We dropped \nReposLicense{} without a permissive license and \nReposBenchmark{} used by
existing Rust benchmarks, leaving \nReposEligible{}.

\paragraph{Fixes.} From these we collected merged pull requests linked to an issue they close
(Figure~\ref{fig:funnel}). We kept a pull request when:
\begin{itemize}\itemsep1pt
\item its author and at least one reporter are people, as far as account names, account types and markers in the text show;
\item labels and wording on the pull request and the issue suggest a bug, not a feature;
\item it is small: at most 3 source files, 80 added or removed source lines, 40 answer lines and 5 changed functions or other items.
\end{itemize}
This left \nFixes{} likely bug fixes in \nFixRepos{} repositories. The rules are automatic, and we did not check by hand
that each one is a bug.

\paragraph{Answers.} We compare the code just before the fix with the code just after it, and leave out test code. Answer
lines are the lines the fix removed or replaced. Where it only added code, the answer is the line just before the
addition. We then parse the older version to find the function or other item (such as a struct or a macro) around each
line. The label is therefore \emph{where this fix changed the code}, which can differ from where the mistake was made.

\paragraph{Questions.} Each fix gives up to three questions from its report, which we cut at 6,000 characters per issue.
\begin{itemize}\itemsep1pt
\item \textbf{Files.} The model sees the paths of the project's source files, without their contents. Lists are capped at
300 paths. For larger projects we keep the paths in the same crate (Rust's unit of code) as the answer and fill up
with others. This uses the answer, so we report these questions separately in Section~\ref{sec:results}.
\item \textbf{Functions.} The model sees the full text of the changed files and, where it fits, one unchanged file from the same
crate that shares many words with the report.
\item \textbf{Lines.} The model sees only the changed functions or items, with three lines around each, and line numbers.
Only fixes to a single file are used. In \nUnseenLines{} of these questions, the fix also changed a line outside any
function, such as an import, which is not shown. At least one answer line is always shown, and no score in this paper
depends on the hidden ones.
\end{itemize}
The function and line questions start from the right files. They measure whether a model can pinpoint the change once it
is looking in the right place, and are not a search over the whole repository.

\paragraph{Leaving out give-aways.} In \nNamesAnswerShare\% of all \nQuestions{} questions, the report already names a file or
function that is an answer. We dropped these. In the benchmark we also dropped line questions whose report points at an answer
line, such as a panic message with a line number. The training set keeps \nTrainCites{} of those, marked in a column.

\paragraph{Split.} A hash of the repository name sends about one repository in ten to the benchmark. We then removed benchmark
repositories whose owner also has training examples, because sibling projects share code. Apart from that step, no model's answers played a part
in choosing benchmark questions. The benchmark takes at most one
question per fix and 12 per repository, up to 350 per task, in an order set by a hash. We looked for near copies across the split
by comparing five-word sequences in reports and in code, and found no pair that shares half of them (Jaccard similarity of 0.5).

\paragraph{Reasoning.} Qwen4-35B-A3B \citep{qwen4}, an open-weight model released under Apache-2.0, served as the teacher. It
got the same prompt as in the benchmark, without the fix or the answer. We gave it questions in rounds, starting with the
repositories that had the fewest examples so far. It answered \nTeacherTasks{} questions on one desktop machine, with a
second try when the first was wrong or was filtered out, and was right at least once on \nTeacherSolved{}. ``Right'' here
and below means that the answer passed the scorer we used at the time. The released examples also pass the final, slightly stricter one. We then removed answers with
certain phrases in the reasoning, which is the subject of Section~\ref{sec:history}. After final checks, \nTrainRows{}
examples remained.

\section{What is in it}
\label{sec:contents}

\begin{table}[t]
\centering\small
\caption{\textbf{Contents of the release.} Choices are the paths, items or lines shown in a benchmark question.}
\label{tab:contents}
\begin{tabular}{@{}lrrrl@{}}
\toprule
Task & Training & Benchmark & Median choices (range) & A question is solved when \\
\midrule
Files & \nTrainFile{} & \nTestFile{} & \nCandFileMedian{} (\nCandFileMin{}--\nCandFileMax{}) & first file listed was changed \\
Functions & \nTrainFunc{} & \nTestFunc{} & \nCandFuncMedian{} (\nCandFuncMin{}--\nCandFuncMax{}) & first item listed was changed \\
Lines & \nTrainLine{} & \nTestLine{} & \nCandLineMedian{} (\nCandLineMin{}--\nCandLineMax{}) & first line is right, and so are at least half \\
 & & & & \quad of the different lines listed \\
Failing test & \nTrainTestFormat{} & 0 & -- & first item listed was changed \\
\midrule
Total & \nTrainRows{} & \nTestRows{} & & \\
Repositories & \nTrainRepos{} & \nTestRepos{} & & \\
Fixes & \nTrainFixes{} & \nTestFixes{} & & \\
\bottomrule
\end{tabular}
\end{table}

Table~\ref{tab:contents} lists the contents. \nTrainOneRowRepos{} of the \nTrainRepos{} training
repositories appear once, and the largest contributes \nTrainLargestRepo{} examples. The fixes were merged between 2016
and December 2026, and \nTestNewShare\% of the benchmark is from 2026. Every row has the pull request, the
issues, both commits, the merge date and the license of its repository, so a user can select recent fixes or certain
licenses.

Nine training questions start from a failing test instead of a report. They come from a side experiment in which we ran a
project's tests with and without the fix. For \nValOk{} of \nValTried{} fixes, the tests passed
with the fix and failed without it. In \nValCompile{} of those, the failure was that the tests did not compile. All answers in the release, including these nine, come from the code change itself.

We checked every released row. Its answer passes the scorer, its files are among those listed or shown,
and no benchmark line question can be passed by listing every line.

\section{Baselines}
\label{sec:results}

\paragraph{Scoring.} The model lists its guesses from most to least likely. Files and functions count as solved when the first guess
is a place the fix changed. For lines, the first line must be right and so must at least half of the different lines
listed. A model does not have to find
every changed place.

\paragraph{Models.} We ran three open-weight models in 4-bit form on one NVIDIA DGX Spark: Qwen4-35B-A3B \citep{qwen4}, Mistral 5
Nano Preview \citep{mistral5} and Muse Glimmer 1.5 30B \citep{glimmer}. Each got one try per question, with the same prompt, randomness turned off and up to
8,192 tokens per reply. Qwen4 also wrote the training reasoning, but it was not trained on it. None of
the models was tuned on \ds{}.

\paragraph{Simple methods.} BM25 \citep{robertson2009bm25} ranks the choices by the words they share with the report. For a random
guess we give the expected score of picking one choice.

\begin{table}[t]
\centering\small
\caption{\textbf{Benchmark results}, in percent of questions solved. Brackets are 95\% intervals from resampling whole
repositories, since questions from one repository are related.}
\label{tab:results}
\setlength{\tabcolsep}{5pt}
\begin{tabular}{@{}lllll@{}}
\toprule
 & Files (\nTestFile{}) & Functions (\nTestFunc{}) & Lines (\nTestLine{}) & All (\nTestRows{}) \\
\midrule
Muse Glimmer 1.5 30B & \nGlimmerFile{} {\scriptsize\nGlimmerFileCi} & \nGlimmerFunc{} {\scriptsize\nGlimmerFuncCi} & \nGlimmerLine{} {\scriptsize\nGlimmerLineCi} & \nGlimmerAll{} {\scriptsize\nGlimmerAllCi} \\
Mistral 5 Nano Preview & \nMistralFile{} {\scriptsize\nMistralFileCi} & \nMistralFunc{} {\scriptsize\nMistralFuncCi} & \nMistralLine{} {\scriptsize\nMistralLineCi} & \nMistralAll{} {\scriptsize\nMistralAllCi} \\
Qwen4-35B-A3B & \nQwenFile{} {\scriptsize\nQwenFileCi} & \nQwenFunc{} {\scriptsize\nQwenFuncCi} & \nQwenLine{} {\scriptsize\nQwenLineCi} & \nQwenAll{} {\scriptsize\nQwenAllCi} \\
\midrule
BM25 word matching & \nBmFile{} & \nBmFunc{} & \nBmLine{} & \nBmAll{} \\
Random guess & \nRandomFile{} & \nRandomFunc{} & \nRandomLine{} & \nRandomAll{} \\
\bottomrule
\end{tabular}
\end{table}

\paragraph{Results.} The models solve \nQwenAll\% to \nGlimmerAll\% of the questions, and word matching solves \nBmAll\%
(Table~\ref{tab:results}). Glimmer and Mistral are both ahead of Qwen4, by \nGlimmerVsQwen{} points
\nGlimmerVsQwenCi{} and \nMistralVsQwen{} points \nMistralVsQwenCi{}. Between Glimmer and Mistral the
difference is \nGlimmerVsMistral{} points \nGlimmerVsMistralCi{}, too small to call. \nSolvedNone{} questions
(\nSolvedNoneShare\%) are solved by none of the three, and \nSolvedAll{} (\nSolvedAllShare\%) by all three.

\begin{figure}[t]
\centering
\includegraphics[width=0.95\linewidth]{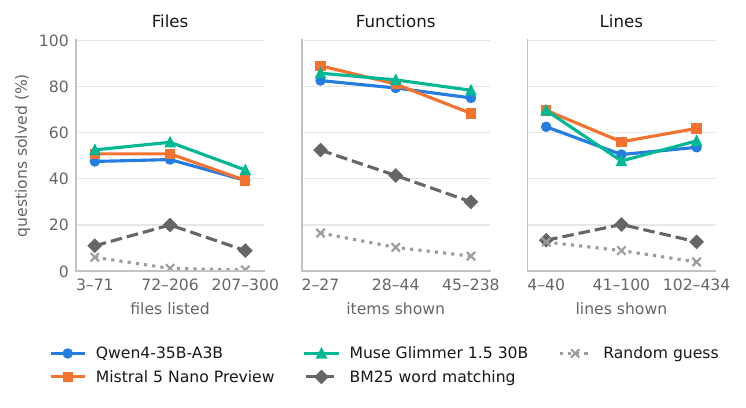}
\caption{\textbf{The models beat word matching in every group, with few choices or many.} Each panel splits its
questions into three groups of similar size by how many files, items or lines are shown.}
\label{fig:candidates}
\end{figure}

\paragraph{What makes a question hard.} Every model scores lowest on file questions, where it sees only paths, and highest on
function questions, where the right file is already open. Word matching also does best there, at \nBmFunc\%.
All three models do worse on the file and function questions with the most choices than on those with the fewest. On
lines there is no steady trend (Figure~\ref{fig:candidates}).

Two parts of the design could have made questions easier. One is cutting long path lists with knowledge of the answer. On
the \nLongListTasks{} questions with 300 paths, the models score \nLongListMistral\% to \nLongListGlimmer\%, below their
overall file scores. The other is showing only changed files. Function scores are similar with an extra unchanged file
(\nDecoyMistral\% to \nDecoyQwen\%, \nDecoyTasks{} questions) and without one (\nNoDecoyQwen\% to \nNoDecoyGlimmer\%,
\nNoDecoyTasks{} questions).

\paragraph{Older and newer fixes.} A model may have seen a public fix during its training. If that helped a lot,
we would expect lower scores on the most recent fixes. With the same mix of tasks in both periods, the difference between fixes from 2026
and older ones is \nQwenRecent{} points \nQwenRecentCi{} for Qwen4, \nMistralRecent{} \nMistralRecentCi{} for Mistral and
\nGlimmerRecent{} \nGlimmerRecentCi{} for Glimmer. We see no clear drop, though these intervals leave room for a moderate
one. Table~\ref{tab:years} in the appendix has the scores by year. The merge date in every row lets users repeat it for
their own model and cutoff.

\section{The reasoning behind right answers}
\label{sec:history}

A common way to make training data for reasoning is to let a model answer many questions and keep the answers that are
right. The answer is checked, but the reasoning is not. While reading kept examples, we saw phrases such as ``I recall'' or
``the actual fix probably''. We wanted reasoning that works from the report and the code shown, so we counted such phrases
and filtered them out.

\paragraph{What we counted.} We wrote three groups of text patterns, for claims to recall something, for statements about what the
project's fix did, and for mentions of the actual or upstream code, meaning the project's own later version
(Appendix~\ref{app:patterns}). We call a match \emph{history language}. We count first tries only. The teacher got a second
try when the filter in use at the time flagged an answer, so counting every try would count such answers too often.

We saved \nRightAnswers{} of the \nFirstRight{} right first answers, and \nHistory{} of them matched, or \nHistoryShare\%. The filter had flagged
\nUnsavedFlagged{} of the \nUnsaved{} we did not save. A narrower set, only ``I recall'', ``I
remember'', ``let me recall'' and ``from memory'', matched \nSaysRecallShare\%. For \nTold{} of the
\nRightAnswers{}, the saved prompt includes the instruction ``do not rely on remembered versions of the repository'', and
\nToldHistoryShare\% of those matched.

These are counts of phrases. We have not checked by hand how often a match is a real claim to remember, and a match does
not show that the model had seen the fix. ``The actual fix'' can also introduce a guess.

\begin{figure}[t]
\centering
\includegraphics[width=0.92\linewidth]{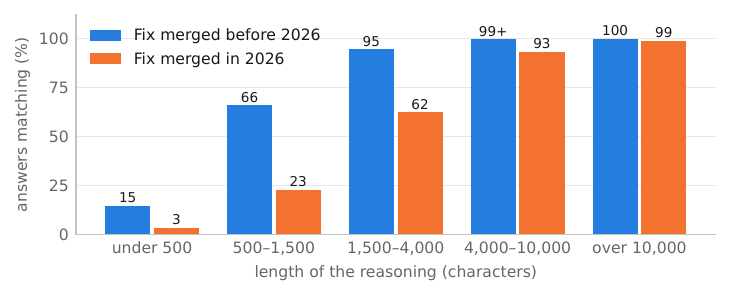}
\caption{\textbf{Reasoning about older fixes uses more history language in all five length groups.} Share of right first
answers that match, by the length of the reasoning and the date of the fix.}
\label{fig:history}
\end{figure}

\paragraph{Date and length.} For fixes merged before 2026, \nHistoryOld\% of right first answers matched, and for
fixes merged in 2026, \nHistoryNew\%. Long reasoning has more room for such a phrase, and
reasoning about older fixes tends to be longer, so Figure~\ref{fig:history} compares answers of similar
length. The gap is there in all five groups and nearly closes for the longest reasoning, where almost everything matches.
With both periods given the same mix of lengths, it is \nGapEven{} points \nGapEvenCi{}, down from \nGapRaw{} points
\nGapRawCi{} (95\% intervals from resampling repositories). The two periods also differ in projects and types of
question, so we cannot say that the date itself is the cause.

\paragraph{What removing it changed.} We dropped every match, along with answers that discuss how they will be graded.
Right first answers had a median of \nCharsBefore{} characters of reasoning, and \nNewBefore\% were about
fixes from 2026. In the released training set, which includes second tries, the median is \nCharsAfter{} characters and the share is
\nTrainNewShare\%. The released reasoning is shorter and leans towards recent fixes.

The patterns in the appendix can be run on other training data made this way. Whether such language harms a
model trained on it is a separate question that needs a training experiment.

\section{Limits}
\label{sec:limits}

\begin{itemize}\itemsep2pt
\item \textbf{The answer is what one fix changed.} A bug can sometimes be fixed elsewhere, and a fix can include
unrelated edits. In a study with labels by hand, \citet{r2011_06244} estimated that 66\% to 87\% of the changes to
production code in bug-fixing commits fix the bug itself. We keep only small fixes, but have not checked a sample of
our own labels by hand.
\item \textbf{Some reports may not describe bugs.} We picked fixes by labels and wording and did not check each one by hand. A
2026 study \citep{r2611_05314} sorted the reports in five bug localization datasets with a language model and judged that on average
35\% were not bugs. On the benchmark they tested, removing those reports lowered the scores of all six methods.
\item \textbf{The questions are given context, not a repository.} File questions show paths and no code, so they test
what a model can infer from names. \citet{r2611_38872} show that localizers can depend heavily on such names. Function and line questions start in the right file.
\item \textbf{The training set only has questions the teacher got right}, so bugs that are hard for that model are missing.
The benchmark is not filtered this way.
\item \textbf{The reasoning is checked only at its end.} The final answer passed the scorer. The steps before it were
filtered by patterns but not verified, and patterns can miss cases.
\item \textbf{The code is public.} Any model may have seen these repositories. We leave training a model on
\ds{} to future work.
\end{itemize}

\section{Availability}

The dataset is at \hfref{datasets/anik-jha/rustspots}, with the scoring script \texttt{grade.py}. This paper
describes version 1.2. Each row keeps the license of its source repository, mostly Apache-2.0 or MIT, in a column. Email
addresses found by a pattern were replaced, and maintainers can ask for their repository to be removed. To add a model
to Table~\ref{tab:results}, run the \nTestRows{} prompts, save the replies and run the script.

\section{Conclusion}

\ds{} turns GitHub issues and merged fixes from \nAllRepos{} Rust repositories into questions about where the fix changed
the code, at the level of files, functions and lines. A script scores all \nTestRows{} benchmark questions in under a second.
Muse Glimmer 1.5 30B, Mistral 5 Nano Preview and Qwen4-35B-A3B, in 4-bit form on one NVIDIA DGX Spark, solve \nGlimmerAll\%,
\nMistralAll\% and \nQwenAll\% of them, and \nSolvedNone{} questions beat all three. The dataset and the scoring script are
public. Every row carries its merge date, so a model can be scored separately on fixes merged after its training data ends.

\appendix

\section{Results by year of the fix}

\begin{table}[!h]
\centering\small
\caption{\textbf{Scores by year of the fix.} Percent of benchmark questions solved, with 95\% intervals from
resampling repositories. The mix of tasks differs between years.}
\label{tab:years}
\begin{tabular}{@{}lrlll@{}}
\toprule
Merged & Questions & Qwen4-35B-A3B & Mistral 5 Nano & Glimmer 1.5 30B \\
\midrule
\nYearRows
\bottomrule
\end{tabular}
\end{table}

\section{Prompts}

The system message for the report questions is:
\begin{lstlisting}
You are an expert Rust engineer doing fault localization: given a bug and some of the code, you
find where the code must change to fix it. Work only from the bug report and the code shown; do
not rely on remembered versions of the repository. Think it through, then end with your answer
as a JSON object in a ```json code block.
\end{lstlisting}
The user message has the repository name, the report, and the paths or code. It ends with one of:
\begin{lstlisting}
Which files must change to fix this bug?
Answer with up to 5 files, most likely first: ```json {"files": ["path/to/file.rs"]} ```

Which functions or items must change to fix this bug?
Answer with up to 5 functions or items, most likely first, each as file and qualified name (for
example "Parser::parse_expr"): ```json {"items": [{"file": "src/x.rs", "name":
"Type::method"}]} ```

Which lines must change to fix this bug?
Answer with the line numbers that must change, most likely first (for code that must be
inserted, the line it goes after): ```json {"lines": [12, 13]} ```
\end{lstlisting}

\section{Patterns for history language}
\label{app:patterns}

Matching ignores case. The first three groups are the history language of Section~\ref{sec:history}. The last removes
talk about grading. Over all tries we saved \nAllSaved{} right answers. \nOnlyGrading{} of them matched only the grading
group, and \nUnmatched{} matched none of the four. \nRepeated{} of those were not released: the final checks removed repeated questions, reports written from one
template, and answers that a later, stricter version of the scorer rejected.
\begin{lstlisting}
# Claims to recall
\b(let me recall|i recall|recall(ing)? (the )?(actual|real|source|original|upstream)|from memory|actual content of|the real (code|source)|actual (upstream )?(fix|commit|pr)\b|upstream fix|the fix pr\b|real \w+ (repo|codebase)|guess the actual)

# What the fix did
\b(?:(?:real|actual|original|true) (?:[\w.-]+ )?(?:fix|patch|change|commit|pr) (?:in [\w./-]+ (?:was|is|did)|was|did|added|removed|replaced|moved)|(?:the )?(?:fix|patch|change) in [\w./-]+ (?:was|repo|did)\b|(?:real|actual|original) (?:[\w.-]+ )?(?:repo|repository|codebase|source|commit)\b|in (?:newer|later|current|recent) versions?\b|what the (?:real|actual|original)|i (?:believe|think|remember|recall)(?: that)? the (?:actual |real )?(?:fix|pr|commit) (?:was|added|changed)|as i (?:recall|remember)|(?:real|actual) fix \(?pr\b|think about (?:the )?actual)

# The actual or upstream code
\b(?:actual|real|original|true|official|historical)\s+(?:[\w./'`#-]+\s+){0,3}(?:fix(?:es)?|patch|commit|pr|pull request|repo|repository|codebase|diff|source|upstream|change|solution)\b|\bknown (?:[\w./'-]+ )?fix\b|\bthey (?:changed|added|removed|replaced|fixed|moved|introduced|switched|renamed|modified)\b|\bfix (?:in|for|from) (?:the )?[\w.-]+/[\w.-]+(?<!\.rs)\s*(?:repo|was|did|is)\b

# Grading
\b(?:grading|grader|graded|swe-?bench|task generator|gold (?:answer|label|patch|lines?)|ground[- ]truth|answer key|the (?:expected|reference) answer|benchmark (?:task|answer|expects))\b
\end{lstlisting}

\section{Settings}

\textbf{Teacher.} Qwen4-35B-A3B in 4-bit form, temperature 1.0, top-p 0.95, top-k 20, low reasoning effort, up to 8,192
tokens. A second try with a new seed followed when the first was wrong or matched the filter in use at the time
(\nSecondTries{} questions; \nThirdTries{} got a third). This makes \nTeacherAttempts{} answers in total.

\textbf{Baselines.} The Basalt engine with its published 4-bit files: \hfref{jesdga/Qwen4-35B-A3B-Basalt} (NVFP4),
\hfref{jesdga/Mistral-5-Nano-Basalt} (MXFP4) and \hfref{jesdga/Muse-Glimmer-1.5-Basalt} (NVFP4). Temperature 0, a
context of 32,768 tokens, and each model's default reasoning effort. Intervals use 10,000 resamples of the \nTestRepos{}
repositories, or 2,000 for the comparison of newer and older fixes.

\textbf{BM25.} $k_1 = 1.2$, $b = 0.75$. Names are split at underscores and capital letters. A file is its path, a
function is its name (counted three times) and its text, and a line is the line with two neighbours on each side.


\begin{thebibliography}{23}
\small

\bibitem[Ahmad et al.(2026)]{r2606_16038}
W.~U.~Ahmad, N.~Ludwig, S.~Majumdar, and B.~Ginsburg.
\newblock Open-SWE-Traces: Advancing Dual-Mode Multilingual Distillation for Software Engineering Agents.
\newblock \emph{\arxivref{2606.16038}}, 2026.

\bibitem[Asad et al.(2026)]{r2611_05314}
M.~Asad, R.~M.~Yasir, Y.~He, Z.~He, and S.~Malek.
\newblock Noisy Issues, Noisy Results: Mislabeling in Information Retrieval-based Bug Localization.
\newblock \emph{\arxivref{2611.05314}}, 2026.

\bibitem[Chen et al.(2025)]{r2503_09089}
Z.~Chen, X.~Tang, G.~Deng, F.~Wu, J.~Wu, Z.~Jiang, V.~Prasanna, A.~Cohan, and X.~Wang.
\newblock LocAgent: Graph-Guided LLM Agents for Code Localization.
\newblock \emph{\arxivref{2503.09089}}, 2025.

\bibitem[Chen et al.(2026)]{r2611_38872}
L.~Chen, Q.~Lao, L.~Wang, H.~Liu, J.~Chen, C.~Shi, and M.~Zhang.
\newblock What File-Level Hits Hide in Bug Localization: Paths, Functions, and Repair.
\newblock \emph{\arxivref{2611.38872}}, 2026.

\bibitem[Elsayed et al.(2026)]{r2607_04729}
T.~Elsayed, S.~Yang, E.~Koh, S.~Goyal, V.~Huang, P.~Ngo, N.~Young, M.~O.~Tehrani, A.~Kang, A.~Kang, et al.
\newblock RustMizan: A Compilable, Contamination-Aware Benchmarking Framework for Rust Vulnerabilities.
\newblock \emph{\arxivref{2607.04729}}, 2026.

\bibitem[Herbold et al.(2020)]{r2011_06244}
S.~Herbold, A.~Trautsch, B.~Ledel, A.~Aghamohammadi, T.~A.~Ghaleb, K.~K.~Chahal, T.~Bossenmaier, B.~Nagaria, P.~Makedonski, M.~N.~Ahmadabadi, et al.
\newblock A Fine-grained Data Set and Analysis of Tangling in Bug Fixing Commits.
\newblock \emph{\arxivref{2011.06244}}, 2020.

\bibitem[Jha(2026)]{r2609_00854}
A.~Jha.
\newblock Does Fault Localization Beat a Fresh Attempt? A Placebo-Controlled Study of Test-Guided Code Repair.
\newblock \emph{\arxivref{2609.00854}}, 2026.

\bibitem[Jimenez et al.(2023)]{r2310_06770}
C.~E.~Jimenez, J.~Yang, A.~Wettig, S.~Yao, K.~Pei, O.~Press, and K.~Narasimhan.
\newblock SWE-bench: Can Language Models Resolve Real-World GitHub Issues?
\newblock \emph{\arxivref{2310.06770}}, 2023.

\bibitem[Liang et al.(2025)]{r2506_12286}
S.~Liang, S.~Garg, and R.~Z.~Moghaddam.
\newblock The SWE-Bench Illusion: When State-of-the-Art LLMs Remember Instead of Reason.
\newblock \emph{\arxivref{2506.12286}}, 2025.

\bibitem[Liu et al.(2024)]{r2411_02310}
S.~Liu, L.~Chai, J.~Yang, J.~Shi, H.~Zhu, L.~Wang, K.~Jin, W.~Zhang, H.~Zhu, S.~Guo, et al.
\newblock MdEval: Massively Multilingual Code Debugging.
\newblock \emph{\arxivref{2411.02310}}, 2024.

\bibitem[Ludwig et al.(2026)]{r2609_06780}
N.~Ludwig, W.~U.~Ahmad, S.~Majumdar, and B.~Ginsburg.
\newblock Shortcutting the Fix: Identifying and Categorizing Agentic Exploits in Software Engineering Benchmarks.
\newblock \emph{\arxivref{2609.06780}}, 2026.

\bibitem[Meta(2026)]{glimmer}
Meta.
\newblock Muse Glimmer 1.5 30B, model card.
\newblock \href{https://huggingface.co/meta-models/Muse-Glimmer-1.5-30B}{\nolinkurl{huggingface.co/meta-models/Muse-Glimmer-1.5-30B}}, 2026.

\bibitem[Mistral AI(2026)]{mistral5}
Mistral AI.
\newblock Mistral 5 Nano - NemoChonk 95B (Preview), model card.
\newblock \href{https://huggingface.co/mistralai/NemoChonk-Nano-95B-A7B-Preview}{\nolinkurl{huggingface.co/mistralai/NemoChonk-Nano-95B-A7B-Preview}}, 2026.

\bibitem[Qwen Team(2026)]{qwen4}
Qwen Team.
\newblock Qwen4-35B-A3B, model card.
\newblock \href{https://huggingface.co/Qwen/Qwen4-35B-A3B}{\nolinkurl{huggingface.co/Qwen/Qwen4-35B-A3B}}, 2026.

\bibitem[Reddy et al.(2025a)]{r2505_07849}
R.~G.~Reddy, T.~Suresh, J.~Doo, Y.~Liu, X.~P.~Nguyen, Y.~Zhou, S.~Yavuz, C.~Xiong, H.~Ji, and S.~Joty.
\newblock SweRank: Software Issue Localization with Code Ranking.
\newblock \emph{\arxivref{2505.07849}}, 2025a.

\bibitem[Reddy et al.(2025b)]{r2512_20482}
R.~G.~Reddy, Y.~Liu, W.~Zhao, J.~Doo, T.~Suresh, D.~Lee, C.~Xiong, Y.~Zhou, S.~Yavuz, and S.~Joty.
\newblock SweRank+: Multilingual, Multi-Turn Code Ranking for Software Issue Localization.
\newblock \emph{\arxivref{2512.20482}}, 2025b.

\bibitem[Robertson and Zaragoza(2009)]{robertson2009bm25}
S.~Robertson and H.~Zaragoza.
\newblock The probabilistic relevance framework: BM25 and beyond.
\newblock \emph{Foundations and Trends in Information Retrieval}, 4(1-2):1--174, 2009. \doiref{10.1561/1500000019}.

\bibitem[Singh et al.(2026)]{r2610_03176}
A.~Singh, A.~Pathak, and N.~Singh.
\newblock Hindsight-Guided Rationale Distillation for Rare Disease Diagnosis.
\newblock \emph{\arxivref{2610.03176}}, 2026.

\bibitem[Sutawika et al.(2026)]{r2603_17829}
L.~Sutawika, A.~B.~Soni, B.~S.~R.~R, A.~Gandhi, T.~Yassine, S.~Vijayvargiya, Y.~Li, X.~Zhou, Y.~Zhang, L.~M.~Maben, et al.
\newblock CodeScout: An Effective Recipe for Reinforcement Learning of Code Search Agents.
\newblock \emph{\arxivref{2603.17829}}, 2026.

\bibitem[Xiang et al.(2026)]{r2602_22764}
J.~Xiang, W.~He, X.~Wang, H.~Tian, and Y.~Zhang.
\newblock Evaluating and Improving Automated Repository-Level Rust Issue Resolution with LLM-based Agents.
\newblock \emph{\arxivref{2602.22764}}, 2026.

\bibitem[Zan et al.(2025)]{r2504_02605}
D.~Zan, Z.~Huang, W.~Liu, H.~Chen, L.~Zhang, S.~Xin, L.~Chen, Q.~Liu, X.~Zhong, A.~Li, et al.
\newblock Multi-SWE-bench: A Multilingual Benchmark for Issue Resolving.
\newblock \emph{\arxivref{2504.02605}}, 2025.

\bibitem[Zhan et al.(2026)]{r2607_15205}
S.~Zhan, S.~Hu, B.~Feng, H.~Lin, A.~Gong, Z.~Zhou, J.~Zhou, Y.~Hou, H.~Su, and H.~Zheng.
\newblock MM-IssueLoc: A Controlled Benchmark for Evaluating Visual Evidence in Multimodal Repository-Level Issue Localization.
\newblock \emph{\arxivref{2607.15205}}, 2026.

\bibitem[Zhang et al.(2026)]{r2606_07297}
S.~Zhang, Y.~Wang, J.~Liang, Y.~Shi, W.~Zeng, M.~Wang, S.~He, N.~Xu, S.~Ye, K.~Cai, et al.
\newblock SWE-Explore: Benchmarking How Coding Agents Explore Repositories.
\newblock \emph{\arxivref{2606.07297}}, 2026.

\end{thebibliography}
\end{document}